\documentclass[a4paper,11pt]{article}
\usepackage{aaskaiid}
\usepackage{orcidlink}
\usepackage{aas_macros}
\newcommand{\degr}{$^\circ$}

\newcommand{\arcsec}{$''$}
\newcommand{\zph}{$z_{\rm phot}$}
\newcommand{\zsp}{$z_{\rm spec}$}

\newcommand{\Msun}{~M$_{\odot}$}

\newcommand{\HI}{H\,{\sc i}}

\title{Odd Radio Circles -- an exciting new class of radio sources}
\ShortTitle{Odd Radio Circles -- an exciting new class of radio sources}

\author[1,2]{B\"arbel S. Koribalski
\orcidlink{https://orcid.org/0000-0003-4351-993X}}
\ShortName{B.S. Koribalski} 

\affiliation[1]{Australia Telescope National Facility, CSIRO, Space and Astronomy, P.O. Box 76, Epping, NSW 1710, Australia}
\emailAdd{Baerbel.Koribalski@csiro.au} 
\affiliation[2]{School of Science, Western Sydney University, Locked Bag 1797, Penrith, NSW 2751, Australia}

\abstract{Odd radio circles (ORCs)  are newly discovered, edge-brightened rings around massive early-type galaxies. They are distinct, circumgalactic radio rings with diameters of several hundred kpc and no currently known counterparts at non-radio wavelengths. We find that most ORCs reside in fossil galaxy groups, with their host galaxies the brightest member. While ORCs are very rare, intensified searches keep finding more and continue to expand the observed range of ring sizes, morphologies and luminosities. We note that ORCs somewhat resemble radio relics around galaxy clusters, but are smaller, more circular and brighter than expected based on cluster scaling relations. 

\vspace{0.3cm}

Based on their observed properties, it seems that at least some ORCs are shock-brightened radio relics that formed via outwards moving merger shocks driving into the circumgalactic medium of their host galaxy, including surrounding fossil plasma. This is based on high-resolution, cosmological simulations (conducted prior to their discovery) that reveal circular shock fronts, very much resembling ORCs, around massive early-type galaxies during their evolution and growth via mergers. Other proposed formation scenarios include precessing jets, accretion shocks, starburst winds and shock-lobe interactions. 

\vspace{0.3cm}

The discovery of ORCs was made possible by large-scale radio surveys such as the Evolutionary Map of the Universe (EMU) project under way with the Australian SKA Pathfinder (ASKAP) thanks to the telescope's wide field of view, high angular resolution and excellent sensitivity to extended, diffuse radio emission. The SKA, with even higher resolution and sensitivity as well as much broader frequency coverage, will provide the knowledge leap needed to assess and inform ORC formation models. SKA will find more ORCs near and far, deliver detailed studies of ORC morphologies, map their polarisation and spectral index distributions, and enable comparison with high-resolution simulations. } 

\begin{document}
\include{journal-names}
\maketitle

\section{Introduction}

The discovery of Odd Radio Circles \citep[ORCs,][]{Norris2021-ORCs, Koribalski2021} and -- more recently -- ORC-like radio shell systems \citep{Koribalski2024-Physalis} occurred thanks to large-area ASKAP survey science projects \citep{Johnston2008, Hotan2021} that continue to deliver vast amounts of deep, high-resolution radio continuum data. 

The two largest ASKAP projects are the {\it "Evolutionary Map of the Universe"} \citep[EMU,][]{Norris2011, Norris2021-EMUPS, Hopkins2025-EMU}, and the {\it "Widefield ASKAP L-band Legacy All-sky Blind surveY"} \citep[WALLABY,][]{Koribalski2012,Koribalski2020}.  While both surveys produce high resolution radio continuum images at 944~MHz and 1.4~GHz, respectively, WALLABY's main focus is on \HI\ imaging of the nearby Universe \citep[e.g.,][]{Kleiner2019, Lee-Waddell2019, 
Westmeier2022, Murugeshan2024}. The huge discovery space opened by ASKAP's science-ready data outputs has already led to many exciting results \citep[for highlights see][]{Koribalski2022-IEEE}. 

\begin{figure}[htb] % Figure 1
\centering
 \includegraphics[width=13cm]{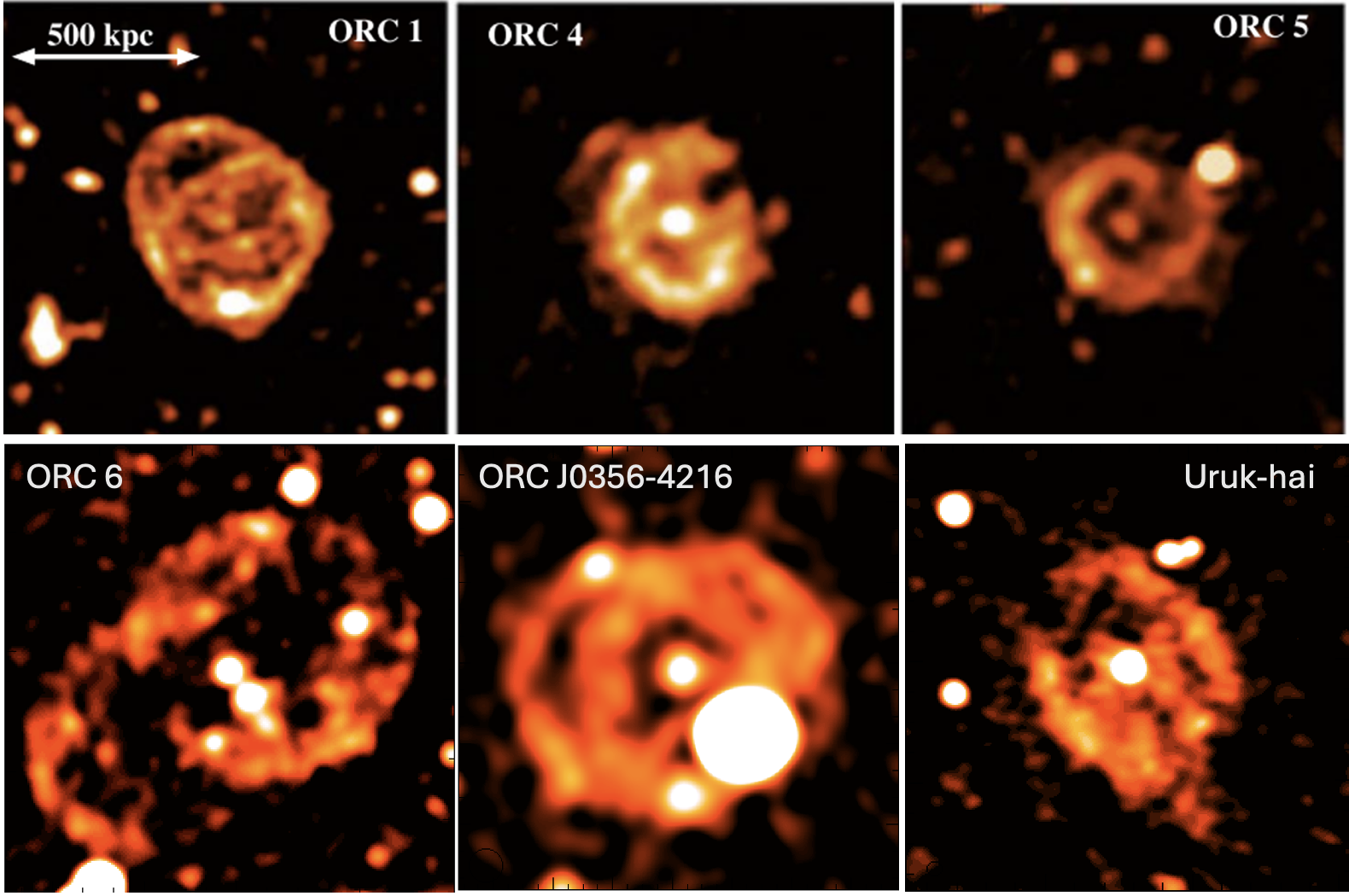}
\caption{Radio continuum images of odd radio circles (ORCs) with massive early-type host galaxies in their centres. From top left to bottom right: MeerKAT 1.2~GHz image of ORC~1 (\zsp\ = 0.55, N21, N22), GMRT 325~MHz image of ORC~4 (\zsp\ = 0.45, N21), ASKAP 944~MHz image of ORC~5 (\zsp\ = 0.27, K21, K26), ASKAP 944~MHz image of ORC~6 (\zph\ $\approx$ 0.18, D23, K26), ASKAP 944~MHz image of ORC~J0356--4216 (\zph\ $\approx$ 0.50, T25), and LOFAR 144~MHz image of ORC~J1633+1441 (\zsp\ = 0.13, G26). --- References: N21: \citet{Norris2021-ORCs}, N22: \citet{Norris2022}, K21: \citet{Koribalski2021}, D23: \citet{Dolag2023}, K26: \citet{Koribalski2026-ORC6}, T25: \citet{Taziaux2025}, and G26: \citet{deGasperin2026}. }
\label{fig:orcs}
\end{figure}

The first odd radio circle, ORC~2103--6200 (ORC~1), was found in ASKAP EMU 944 MHz data, closely followed by another stunning source, ORC~J1555+2726 (ORC~4), in GMRT 325~MHz data, both having diameters of about one arcminute \citep{Norris2021-ORCs}. The subsequent ASKAP discovery of ORC~0102--2450 \citep[ORC~5,][]{Koribalski2021} established the importance of the massive early-type galaxy in the centres of ORCs. The three ORCs are shown in  Figure~\ref{fig:orcs} (top row). 

The displayed high-resolution radio continuum images highlight the ORC's edge-brightened outer radio rings and complex internal radio structure. As the search for ORCs intensifies, we added the peculiar double ring of ORC~J1841--6547 \citep[ORC~6,][]{Dolag2023, Koribalski2026-ORC6} and ORC~J1027--4422 \citep{Koribalski+Veronica2024} to our collection, followed by ORC~J0219--0505 \citep[the MIGHTEE ORC,][]{Norris2025-MIGHTEE} and another double ring, ORC~J0356--4216 \citep{Taziaux2025}. Among these, ORC~J0219--0505 with a diameter of only 114~kpc \citep{Norris2025-MIGHTEE}, is currently the smallest known ORC. Using source finding tools, \citet{Gupta2025-ORCs} added yet more ORC candidates and other peculiar sources, while \citet{deGasperin2026} published  their LOFAR collection of ORCs and related sources. We show ORC~J1841--6547, ORC~J0356--4216 and ORC J1633+1441 (Uruk-hai) in Figure~\ref{fig:orcs} (bottom row).

ORCs are a new class of extragalactic sources, distinct and different from other well-known radio rings, such as star-forming rings in nearby, face-on spirals and collisional rings (both clearly seen in optical and FUV images) or Galactic / Magellanic supernova remnants (SNRs) and planetary nebulae (PNe). Their shapes somewhat resemble radio relics around galaxy clusters (see Section~1.3), but ORCs are smaller and associated with fossil galaxy groups. While high foreground extinction may occasionally make it difficult to securely identify the host galaxy \citep[e.g.,][]{Koribalski+Veronica2024}, a massive early-type galaxy at the ORC centre is a key attribute. 

The range of ORC morphologies (single, double, multiple, ...) is growing, thanks to the on-going efforts and discoveries by dedicated research groups around the world, and it is possible that more than one emission mechanism may be responsible for their observed characteristics. Everything points at ORCs being formed by shocks, originating either from the host galaxy and moving outwards or external, related to their large-scale environment. The former scenario is compelling as it directly links the shocks to the properties of the ORC host galaxies, which appear to all be massive early-type galaxies. From simulations, we know that outwards moving merger shocks occasionally forming during the evolution and growth (via accretion and galaxy mergers) of a massive early-type galaxy can form ORCs with a wide range of morphologies \citep{Dolag2023, Ivleva2026}. Other notable ORC formation mechanisms include starburst-driven winds \citep{Norris2021-ORCs, Norris2022, Coil2024}, precessing jets \citep{Nolting2023},  jet-inflated bubbles \citep{LinYang2024}, accretion shocks \citep{Yamasaki2024} and shock -- relic lobe interactions \citep{Shabala2024}. Since ORCs are rare and were only recently discovered, we are still learning about their properties. Notably, the appearances of ORCs change significantly with observing frequency as demonstrated by \citet{Bruno2026} for ORC~4. Distinct rings are observed at $\sim$1~GHz, produced by shocks, while diffuse radio emission from a range of processes dominates at low frequencies. Telescope resolution and sensitivity play a major role in identifying ORCs, with SKA promising a major leap in our understanding and classification of ORCs. \\

\subsection{Radio shell systems}

A recent game changer for understanding the formation of ORCs has been the discovery of several radio shell systems around nearby early-type galaxies. These include the Physalis system \citep{Koribalski2024-Physalis} and the Cloverleaf system \citep[][Koribalski et al., in prep.]{Dolag2023}, both discovered in ASKAP images. The host galaxy pair of Physalis (ASKAP J1914--5433), which consists of the dominant early-type galaxy ESO\,184-G042 and its companion LEDA\,418116, is part of a loose group at a distance of only 75~Mpc. The system's outer radio shells (diameter $\sim$ 145~kpc) are likely associated with merger shocks during the formation of ESO\,184-G042 and resemble ORCs. The host of the Cloverleaf system (ASKAP J1137--0050) is the massive early-type galaxy CGCG\,012-043 ($z = 0.046$) which also resides in a group. Its outer radio shells span about 8.4~arcminutes or 460~kpc at the host galaxy redshift. The optical properties of its host galaxy indicate a merger history, and merger shocks are likely responsible for forming the observed radio shells. In Figure~\ref{fig:cloverleaf} we show preliminary ASKAP radio images highlighting the Cloverleaf's peculiar inner and outer shells. Several other radio shell systems are under investigation.

The relatively low redshifts of both the Cloverleaf and Physalis systems allowed for the detection of associated, but offset X-ray emission, at the location of the largest companion galaxy \citep[e.g.,][Khabibullin et al., in prep.]{Koribalski2024-Physalis, Bulbul2024}. In new zoom-in simulations to explain the formation of ORCs, \citet{Ivleva2026} reproduce this behaviour. Detecting X-ray emission from more distant ORCs is difficult, which makes these nearby radio shell systems excellent laboratories to study these merger shocks. They also allow for detailed studies of the early-type host galaxies, their properties (including tidal tails and merger signatures), star formation histories and environments. Currently missing are deep polarisation observations, which would help in further informing the modeling and understanding the shell formation. \\

\begin{figure*}[htb] % Figure 2
\centering
    \includegraphics[width=1\linewidth]{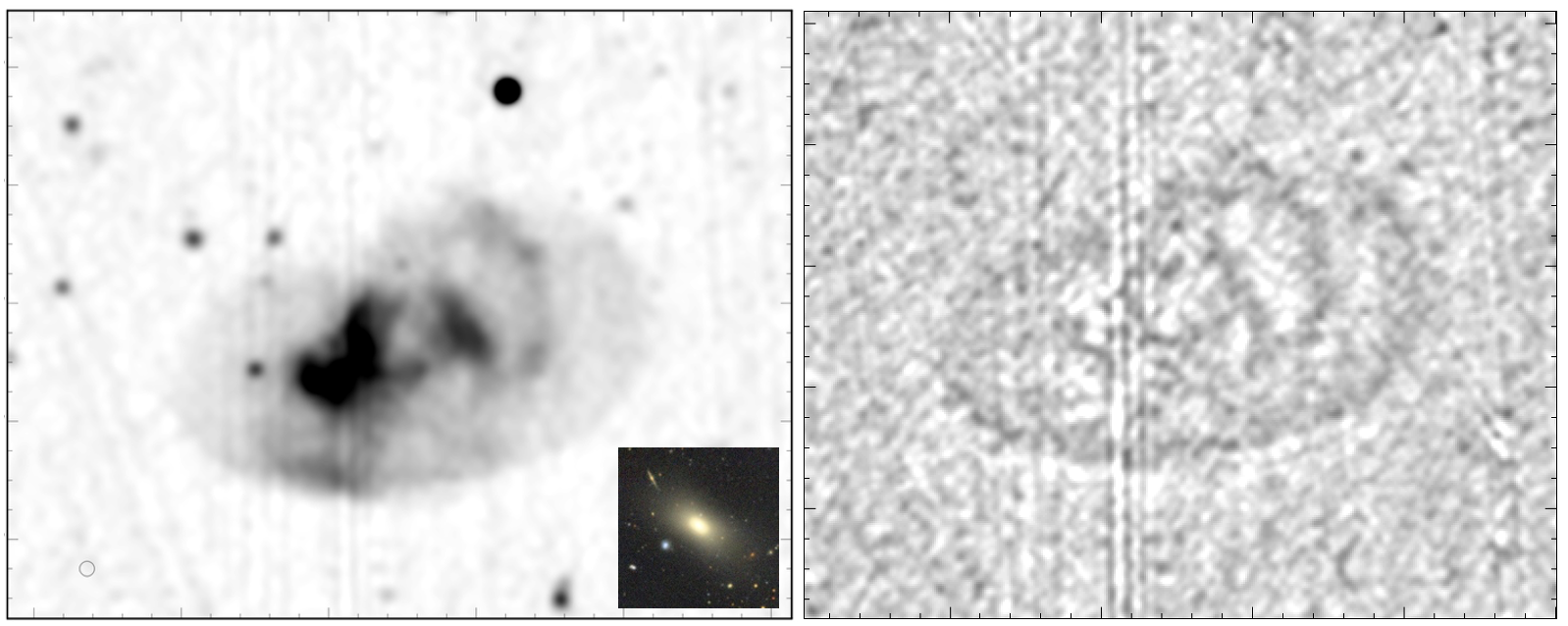}
\caption{The Cloverleaf system (ASKAP J1137--0050), first shown by \citet{Dolag2023}. {\bf -- Left:} ASKAP 944~MHz radio continuum image at 15\arcsec\ resolution. The inset shows a DES-DR10 optical image of the massive early-type host galaxy. {\bf -- Right:} ASKAP clean residual image highlighting the faint inner and outer shells resembling odd radio circles (Koribalski et al., in prep.).}
\label{fig:cloverleaf}
\end{figure*}

\subsection{ORC formation}

Currently proposed ORC formation scenarios include merger shocks, precessing jets, starburst winds and shock-lobe interactions. High-resolution cosmological simulations by \citet{Dolag2023} showed that outward moving shells / bubbles are occasionally forming around massive early-type galaxies via merger shocks during their evolution, very much resembling ORCs. These simulations re-produce most of the ORC characteristics (sizes, shapes, steep spectral index, ...) but find the observed radio rings to be much brighter than estimated from their models. The merger shock scenario was then further explored by \citet{Ivleva2026}, who carried out magnetohydrodynamic zoom-in simulations to model the assembly of a massive galaxy group (virial mass $\sim$10$^{13}$\Msun) with on-the-fly CR treatment. This allowed them to derive the X-ray and radio properties of the system as well as its polarisation fraction. A very different scenario was proposed by \citet{Nolting2023} who explore precessing jets from radio galaxies. They find that the remnants of precessing jets seen end-on may look like ORCs just after the AGN-driven jet has switched off. For other viewing angles, these galaxies display S- and Z-shaped lobes which are observed. Another idea was put forward by \citet{Shabala2024} who simulate the outcomes of a relic radio lobe impacting an external shock front, such as exist in galaxy clusters. Such collisions re-ignite the aging electron plasma in the fading lobe, while the massive black hole in the galaxy's centre has paused its activity, and can produce ring-shaped radio emission when viewed approximately end-on, with the respective host galaxy in the ring centre. Lastly, using optical emission lines, \citet{Coil2024, Coil2026} find evidence for shock ionization in and around the central galaxy of ORC~4, with [O\,{\sc ii}] emission extending to a radius of $\sim$20~kpc. Previously, \citet{Norris2022} also considered termination shocks from starburst winds, possibly driven by events a few Gyr ago.

While some models produce 3D bubbles / shells \citep{Dolag2023, Ivleva2026}, others form 2D rings \citep{Nolting2023, Shabala2024}. As demonstrated by \citet{Shabala2024}, shock-lobe interactions would also result in off-centre rings and ellipses depending on the viewing angle. This is a testable distinction as 3D bubbles / shells created by merger shocks would result in full or partial rings centred on the host galaxy. High image resolution is required to measure the ring ellipticity and host galaxy offset from the ring centre.  \\

\subsection{Radio relics around galaxy groups and clusters}

\begin{figure}[htb] % Figure 3
\centering
 \includegraphics[width=13cm]{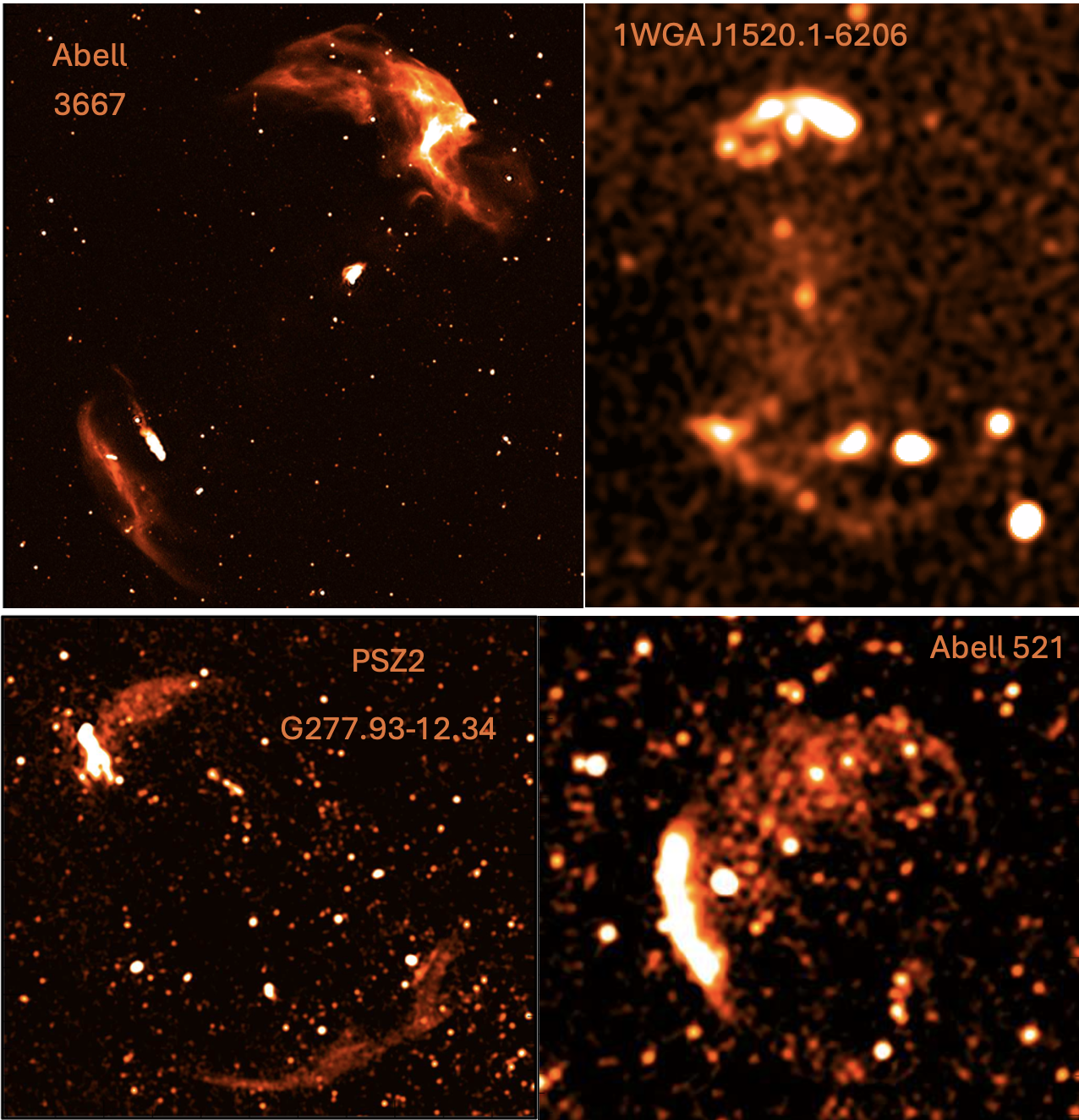}
\caption{Radio continuum images of double radio relics around galaxy clusters. North is to the top and East to the left. --- From top left to bottom right: Abell~3667 ($z = 0.0553$), 1WGA J1520.1--6206 ($z =~?$), PSZ2 G277.93+12.34 ($z = 0.158$) and Abell~521 ($z = 0.247$). We show 15\arcsec\ resolution ASKAP EMU 944~MHz images \citep{Hopkins2025-EMU} for all cluster relics except for PSZ2 G277.93+12.34 where we show the 8\arcsec\ resolution MeerKAT 1.2~GHz image from \citet{Koribalski+Veronica2024}. The two clusters on the right also have radio halos \citep[Abell~521:][]{Giacintucci2008, Santra2024}. }
\label{fig:relics}
\end{figure}

Extended, low surface brightness (LSB) radio sources with steep spectra, not directly associated with a galaxy, were first discovered in and around nearby X-ray clusters \citep[][and references therein]{Ballarati1981}, now known as radio halos and radio relics, respectively \citep[e.g.,][]{Ferrari2008, vanWeeren2019}. The need for high angular resolution observations together with high sensitivity to extended LSB emission, makes it challenging to detect the diffuse radio emission from relics, remnant lobes and halos. The high resolution is required to distinguish the LSB diffuse sources from compact sources and radio galaxies, characterize their often complex structure, and enable comparison with optical images. Today's radio interferometers are highly capable to detect the brightest of such structures \citep[e.g.,][]{Koribalski+Veronica2024, Brienza2025}, but the Universe is likely full of much fainter, often very extended LSB emission as also evident from the enormous sizes and faint outer relic lobes of giant radio galaxies \citep[e.g.,][]{Koribalski2026-GRGs}. A collage of double relics around galaxy clusters is shown in Figure~\ref{fig:relics}, including the prominent Abell~3667 double relic first noted by \citet{Rottgering1997}.

Even at the time of writing this chapter, double relics around galaxy clusters with typical sizes $\gtrsim$1~Mpc are of relatively rare occurrence \citep[see, e.g.,][]{Jones2023, Stroe2025}. Low-frequency radio surveys are having a major impact on the field, detecting a wide range of new low surface brightness and steep spectrum radio sources \citep[e.g.,][]{deGasperin2026}. SKA-Low should also be able to find the missing low-power relics around low-mass galaxy clusters and galaxy groups \citep{BrueggenVazza2020, Paul2021}. Compared to galaxy clusters, the radio properties of galaxy groups \citep[see, e.g.,][]{Nikiel-Wroczynski2019, Nikiel-Wroczynski2021} are less explored, but are important as the interactions between group members differ from those in massive clusters. 

Radio relics in the outskirts of galaxy clusters have now been known for several decades. They typically have arc-shaped morphologies, are highly polarised (up to 60 -- 70\%), with steep spectral indices ($\alpha < -1$), and are likely the tracers of the outgoing merger shock waves \citep[e.g.,][]{Giacintucci2008, Kale2012, deGasperin2022, Stroe2025}. Both single and double relics are observed, with the latter spanning $\sim$1 -- 4~Mpc \citep[e.g.,][]{Bagchi2006, Bagchi2011, Bonafede2017}. Investigating double relic scaling relations, \citet{deGasperin2014} find that the higher their radio power, the larger their linear sizes and host clusters masses. For a detailed review of their radio properties (shape, size, energetics, ...) and formation mechanisms see \citet{vanWeeren2019} and \citet{Boess2024}. Examples of double relics around galaxy clusters, which form via outwards moving shocks during cluster mergers in the plane of the sky \citep[e.g.,][]{Paul2011, Brueggen2012-review}, are shown in Figure~\ref{fig:relics}. How the various scaling relations extend to lower cluster masses and (fossil) galaxy groups is under investigation \citep[e.g.,][]{Koribalski2024-Physalis, Koribalski2026-ORC6}. While the study of edge-brightened, arc-shaped radio relics in the outskirts of merging galaxy clusters is well established, such relics around galaxy groups have -- until recently -- been unknown. We propose that at least some of the newly discovered ORCs are shock-brightened radio relics with sizes of several hundred kpc. \\

\section{SKA continuum science}

SKA radio continuum science will explore our Universe from the nearest star-forming galaxies to high-redshift clusters of galaxies, examining structure formation and evolution on all scales, while enabling new discoveries. Nearly all galaxies live in groups, making their study highly relevant. Galaxy groups are smaller and less massive than clusters, their member interactions are slower and generate less powerful shocks. We will continue to explore where ORCs are located on various scaling relations compared to, for example, cluster relics \citep{Koribalski2024-Physalis, Koribalski2026-ORC6} and further enhance our cosmological and zoom-in simulations \citep{Dolag2023, Ivleva2026}. The SKA will be excellent to measure the resolved spectral indices and polarisation properties of large numbers of ORCs, enabling the study of their shock Mach numbers and magnetic fields. 

The composition and sizes of groups also vary substantially, possibly a signature of different evolutionary stages. ORCs reside in fossil groups; they are found around massive early-type galaxies which have grown over time by accreting and merging with companion galaxies in a group environment. As merger shocks re-accelerate the aging electron plasma in their CGM, resulting in the formation of ORCs, their shape is informed by that of the relic lobes. The diffuse emission of the latter sometimes still shows a distinct, even if faint, double lobe structure before becoming less defined and likely more circular. \\

\subsection{SKA forecast for ORCs}

\begin{figure}[htb] % Figure 4
\centering
   \includegraphics[width=1.0\linewidth]{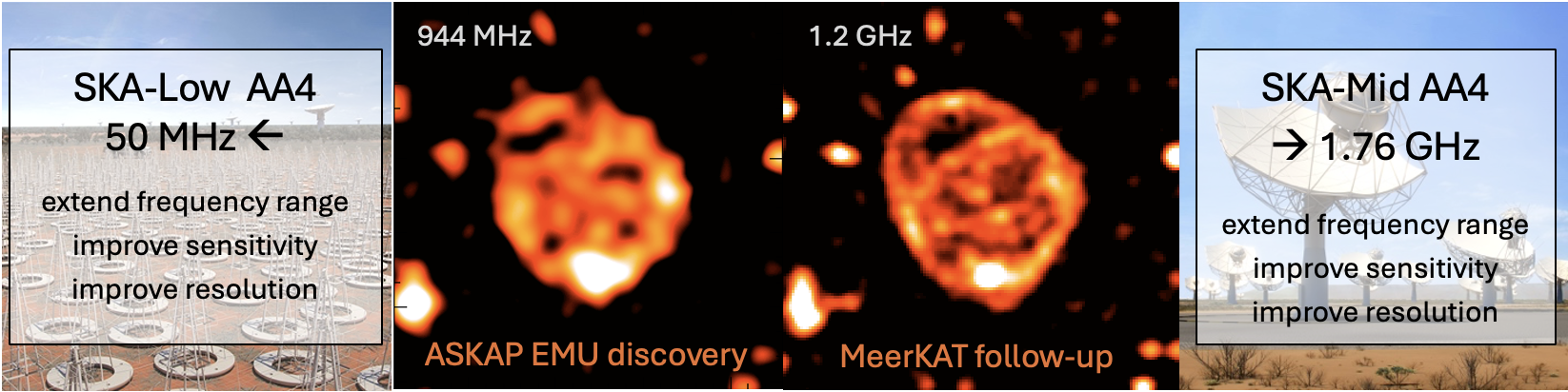}
\caption{SKA-Low AA4 and SKA-Mid AA4 observations together will deliver high-sensitivity radio maps of ORCs at much higher spatial resolutions than previously possible over a frequency range from $\sim$50~MHz to $\sim$2~GHz. The central two panels show the ASKAP EMU 944~MHz discovery and 1.2~GHz MeerKAT follow-up images of ORC~1 \citep{Norris2021-ORCs, Norris2022} with a factor two increase in the spatial resolution. The combination of increased sensitivity and resolution as well as wider bandwidth revealed previously unresolved substructures, suggesting that ORC~1 consists of multiple rings instead of just one radio circle around its massive host galaxy (WISEA~J210258.15--620014.4, \zsp\ = 0.55). The expected SKA AA4 spatial resolutions are $\gtrsim$4\arcsec, 0.7\arcsec\ and 0.4\arcsec\ at 300, 770 and 1400~MHz, respectively.}
\label{fig:ska+orc1}
\end{figure}

\begin{figure}[htb] % Figure 5
\centering
   \includegraphics[width=1.0\linewidth]{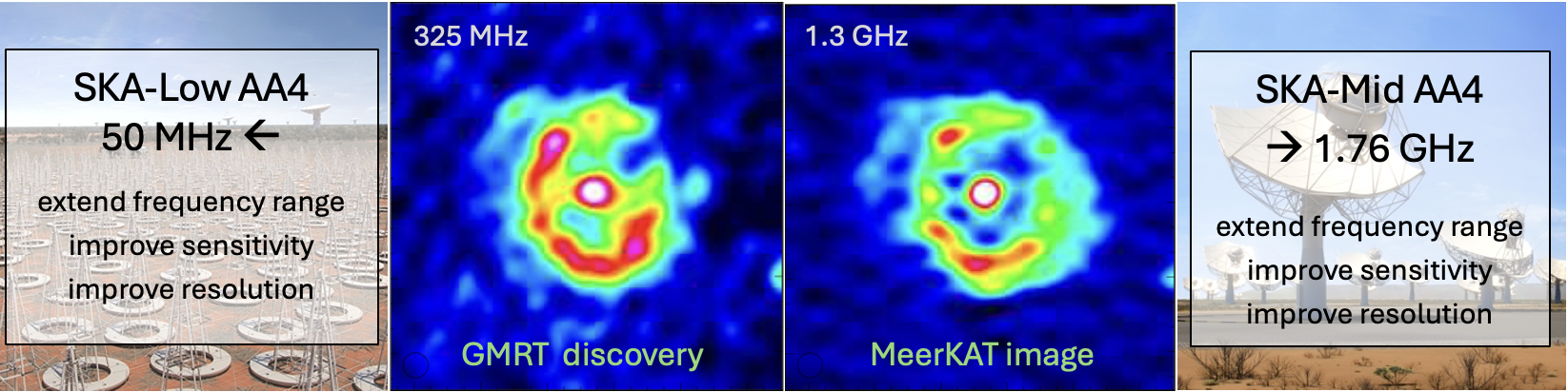}
\caption{SKA-Low AA4 and SKA-Mid AA4 observations together will also deliver high-resolution spectral index and spectral index curvature maps of ORCs, essential to study the shock acceleration mechanisms at play. Here the central two panels show the GMRT 325~MHz discovery \citep{Norris2021-ORCs} and 1.3~GHz MeerKAT \citep{Riseley2024-ORC4} images of ORC~4 at 10\arcsec\ resolution using the same colour scale \citep[see also][]{Bruno2026}. Like cluster relics, ORCs have steep spectral indices. Mapping their spectral indices as well as polarisation properties at high spatial resolution requires high sensitivity to low surface brightness emission, feasible with SKA AA4, and essential for comparison with simulations. }
\label{fig:ska+orc4}
\end{figure}

Radio continuum observations of odd radio circles around massive early-type galaxies touches on four of the five SKA focus areas. While there may be different categories of ORCs and possible formation mechanisms, some appear to be radio relics around dominant E-galaxies in groups, similar to but smaller than radio relics around galaxy clusters. The study of radio emission from and between galaxies in clusters, including diffuse emission from the intracluster medium (ICM) such as galaxy tails, halos, and relics, is one of the SKA focus areas. Weak magnetic fields and cosmic ray electrons give rise to large-scale structures in the ICM. SKA observations will map the intracluster as well as the intragroup medium, shed light on the acceleration mechanisms related to turbulent motions and shocks. Based on the anticipated imaging performance of SKA Phase~1 by \citet{braun2019} we consider the impact on ORC studies in future surveys (see Figures~\ref{fig:ska+orc1} and \ref{fig:ska+orc4} for illustrations of the expected advances).

SKA-Low AA4 will cover 50 to 350~MHz (BW = 300~MHz) with baselines up to 65~km, while SKA-Mid AA4 is expected to cover 350~MHz to at least 15~GHz (though not all bands are funded yet), with baselines up to 150~km. Of interest here are mainly the SKA-Low AA4 band and  the SKA-Mid AA4 band~1 (0.35 -- 1.05~GHz, BW = 700~MHz) and band~2 (0.95 -- 1.76~GHz, BW = 810~MHz). The SKA-Mid AA4 array is a combination of the existing 64 MeerKAT dishes with 133 new SKA dishes. 

Examples of the expected imaging performance: 
\begin{itemize}
    \item SKA-Low AA4 will deliver $\lesssim$4\arcsec\ resolution at 200~MHz with a radio continuum sensitivity of 45~$\mu$Jy\,beam$^{-1}$ in one hour of integration time ('uniform' weighting, $\delta$ = --30\degr).
    \item SKA-Mid AA4 will deliver $\sim$1.2\arcsec\ resolution at 800~MHz with a radio continuum sensitivity of 5.8 $\mu$Jy\,beam$^{-1}$ in one hour of integration time (Briggs robust = 0 weighting).
\end{itemize}

Sensitive SKA surveys up to 2~GHz will deliver new insights into the different evolutionary phases of active galactic nuclei (AGN) and their environment in galaxies. SKA-Low AA4 and SKA-Mid AA4 multi-frequency surveys will provide the necessary combination of high spatial resolution, high sensitivity and spectral coverage to investigate the physics of AGN and their life-cycle. As we move to higher angular resolution, higher sensitivity (especially to low surface brightness emission) and wider frequency coverage, new science will emerge and existing science will be advanced. Regarding this chapter, we expect SKA to 

\begin{itemize}
    \item find more ORCs near and far
    \item deliver detailed studies of ORC morphologies
    \item map their polarisation and spectral index distributions
    \item improve detection of the aging electron plasma in the CGM
    \item map the structure of the CGM at low frequencies
    \item study the radio emission of the central host galaxy 
    \item look for jets, shells, outflows ejected from and around the central host galaxy
    \item deliver statistics: ORCs are rare but how rare ?
    \item enable comparison with high-resolution simulations
    \item improve search algorithms, and
    \item enhance galaxy group studies.
\end{itemize}

\subsection{Morphology}

As shown in Figure~\ref{fig:orcs}, a wide range of ORC sizes (diameters between $\sim$100 and $\sim$700~kpc) and morphologies exist. While some ORCs consist of unbroken rings, many show gaps and brightness variations along the rings. Not only will SKA find many more ORCs, it will deliver much sharper images to better study their structures and distinguish between different formation scenarios. The diffuse emission inside the rings remains difficult to detect, possibly having an even steeper spectral index than found in the rings themselves, and SKA will shed light on this aging plasma, too. As an example we show the GMRT 325~MHz and MeerKAT 1.3~GHz radio continuum images of ORC~4 in Figure~\ref{fig:ska+orc4}, where the diffuse emission inside the ring is notable in the low frequency image. The SKA will allow us to measure the ring widths and ellipticities of ORCs as well as their internal structure. Furthermore, high-resolution imaging of the radio emission associated with the central galaxy may reveal jets, shells or outflows, informing on AGN and starburst activity. 

Most ORCs are likely 3D structures such as bubbles or shells, as produced in the simulations by \citet{Dolag2023} and \citet{Ivleva2026}. In contrast, 2D rings would in projection more often appear as ellipses than circular rings \citep[e.g.,][]{Shabala2024}. High angular resolution is needed to establish the ellipticity of radio rings, and SKA will deliver this. As an example we show the ASKAP 944~MHz and MeerKAT 1.2~GHz radio continuum images of ORC~1 in Figure~\ref{fig:ska+orc1}, where the improvement in angular resolution and sensitivity reveals a previously not visible multi-ring structure. The appearances of ORCs most definitely depend on the telescope array and observing properties, specifically image sensitivity, angular resolution and observing frequency as shown in Figures~\ref{fig:ska+orc1} \& \ref{fig:ska+orc4}. SKA promises to improve on all three aspects, thereby having a major impact on this field of research.

\subsection{Polarisation}

So far, polarised radio emission has been detected in only three of the known odd radio circles -- ORC~1 \citep{Norris2022}, Sauron \citep{Lochner2023} and ORC~J0356--4216 \citep{Taziaux2025} -- where the authors give polarisation fractions of $\sim$30\%. In ORC~1 only the outer ring is highly polarised and the observed field direction is tangential to the ring structure. No polarisation was detected in the MeerKAT 1.2~GHz observations of ORC~5. For other ORCs, the  lack of sufficiently sensitive radio observations so far prevents the study of their polarisation properties. Radio relics around clusters are typically highly polarised with fractional polarisations of 10--50\% at 1.4 GHz \citep[e.g.,][]{vanWeeren2019, deGasperin2022} and magnetic field vectors following the lengths of the relics \citep[e.g.,][]{Kale2012}. Simulations by \citet{Ivleva2026} predict ORCs to have polarisation fractions of up to 20--40\% with more detailed investigations under way. SKA promises to have a major impact in this domain. Comparing SKA observations with detailed simulations for a range of ORC formation scenarios will show which models are the most promising.

\subsection{Spectral index}

\begin{figure*}[htb] % Figure 6
\centering
    \includegraphics[width=0.46\linewidth]{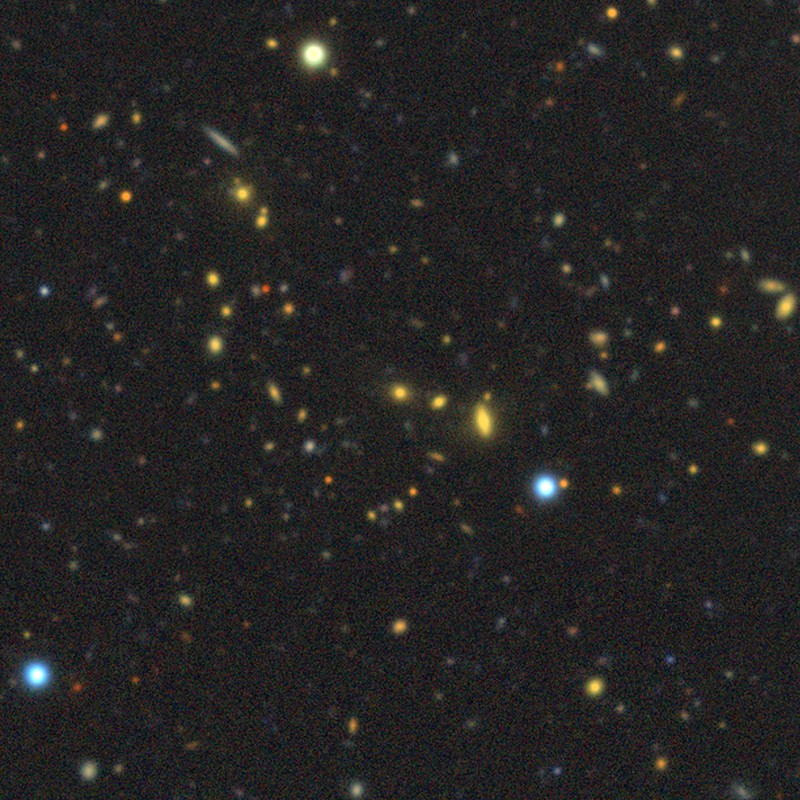}
    \includegraphics[width=0.49\linewidth]{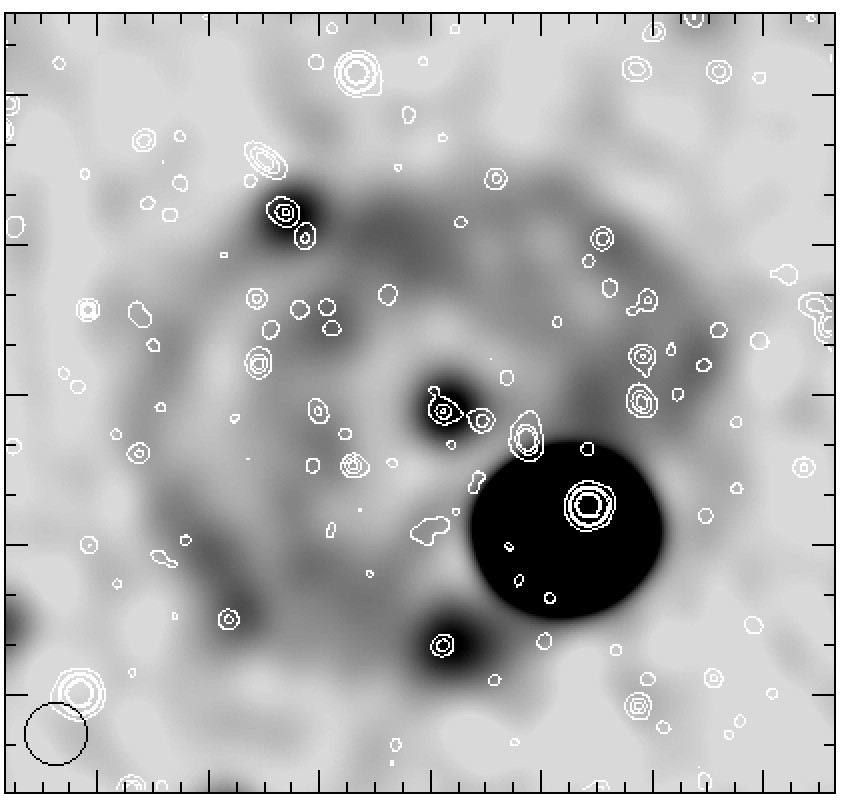}
\caption{On the left side we show a DES-DR10 optical composite image of the ORC J0356--4216 host galaxy and its surroundings, including several companions recognisable by their colours. The image size is about 160\arcsec\ $\times$ 160\arcsec. Displayed on the right side is the ASKAP EMU 944~MHz radio continuum image of ORC J0356--4216, showing its double ring structure with the host galaxy located in the middle of the intersect region. The ASKAP resolution of 12.5\arcsec\ is indicated in the bottom left corner of the panel. Overlaid are white contours from a smoothed DES-DR10 $g$-band image to highlight the locations of galaxies with respect to the radio emission. Each of the two rings has a diameter of $\sim$90\arcsec, corresponding to $540 \pm 40$ kpc at the host redshift of \zph\ = $0.49 \pm 0.07$. }
\label{fig:ORC-J0356-4216}
\end{figure*}

The best spectral index\footnote{The spectral index $\alpha$ is defined as $S \propto \nu^\alpha$, where $S$ is the flux density and $\nu$ the observing frequency.} estimates so far also come from ORC~1. Using multi-telescope data, \citet{Norris2021-ORCs, Norris2022} obtain $\alpha = -1.4 \pm 0.1$ based on the integrated radio continuum emission between 88 and 1284 MHz. Using both SKA-Low and SKA-Mid, we will be able to obtain detailed, wide-frequency spectral index maps of ORCs, look into spectral curvature and gradients across the detected radio emission, not only for their outer shells but also for the diffuse radio emission between core and ring(s). A spectral index gradient across the shell would indicate an age gradient of the electrons, with the outside of the shell, containing newly-shocked electrons, having a flatter spectral index than the aging electrons on the inside of the shell. For the double ring ORC~J0356--4216, shown in Figure~\ref{fig:ORC-J0356-4216},  \citet{Taziaux2025} carry out a detailed study of the spectral characteristics and magnetic field properties. For a multi-wavelength study of ORC~4, shown in Figure~\ref{fig:ska+orc4}, based on LOFAR, uGMRT, MeerKAT and ASKAP data, see \citet{Bruno2026}.

\subsection{ORC host galaxies and their environments} 

In the centres of ORCs we find massive early-type galaxies \citep{Koribalski2021} which are detected in radio emission, although the brightness of the latter varies considerably (as shown in Figure~\ref{fig:orcs}). Future SKA observations will allow to resolve their core regions, potentially identify radio jets, merger activity, and inform on source variability. 

Massive early-type galaxies are known to contain supermassive black holes (SMBHs), whose intermittent activity can be observed in the form of radio jets and lobes, relic emission from previous activity, and/or re-started jets. They are also known to form and grow via galaxy mergers. We find that the ORC host galaxies are typically the brightest members of small groups, based on current deep optical surveys and redshifts.  One such example is shown in Figure~\ref{fig:ORC-J0356-4216}, which introduces ORC~J0356--4216, detected by both ASKAP and MeerKAT  \citep[see][]{Taziaux2025}. Deep optical images reveal a large number of companions based on their colours and derived photometric redshifts. Only a few companions are confirmed around most ORC host galaxies \citep[e.g.,][]{Koribalski2021, Rupke2024, Norris2025-MIGHTEE, Taziaux2025}.

As shown in the high-resolution cosmological simulations by \citet{Dolag2023}, outwards moving merger shocks occur very occasionally during the evolution of massive early-type galaxies. Such merger shocks re-accelerate the aging radio plasma in the galaxy's CGM, which includes fossil plasma from the previously active phase of the galaxy's SMBH. The SKA will play a major role in mapping the extent and structure of the low surface brightness radio emission in galaxy groups and clusters. \\

\section{Conclusions}

Searching for ORCs around massive early-type galaxies and studying their properties is a new and very promising research field. We find that the CGM of their host galaxies, which are typically brightest group galaxies, plays a major role. While some progress will be made in this domain with current SKA pathfinder and precursor telescopes, the SKA promises the knowledge leap needed to understand ORCs and their formation mechanism(s). The increased sensitivity and angular resolution offered by the SKA as well as its broad frequency coverage will allow higher redshift discoveries, targeted searches and detailed continuum, polarisation and spectral index analysis of ORCs and similar sources. Promising ORC formation scenarios currently under consideration include merger shocks, precessing jets, starburst winds and shock-lobe interactions. We propose that at least some of the newly discovered ORCs are shock-brightened radio relics that formed via outwards moving merger shocks, driving from their host galaxy into the CGM, during its evolution and growth via mergers.

Complimentary optical and X-ray observations are under way to further characterize ORC host galaxies and their circumgalactic medium. While the hot gas is difficult to detect for ORCs at redshifts $z > 0.2$, we have been successful in mapping its distribution in the recently discovered, nearby radio shell systems.

With the ASKAP EMU survey project $\sim$50\% complete in its coverage of the southern hemisphere, we have a reasonable handle on the number of ASKAP-detected ORCs and ORC candidates. Other ORC detections in GMRT, MeerKAT and LOFAR images as well as other ASKAP surveys have further increased their numbers. Based on those numbers, we expect the SKA will provide us with the radio properties (morphology, polarisation, spectral index, etc.) of hundreds of ORCs. An ORC population study is also under way. Targeted surveys of fossil groups with dominant E-type galaxies with SKA-Low and SKA-Mid will provide further insights into the occurrence rate and formation of merger relics at masses much lower than galaxy clusters.

ORCs are an example of finding something new and unexpected, inspiring a wide range of searches, follow-up studies and dedicated simulations. While at the time of writing the majority of ORCs are still discovered during by-eye inspections of radio continuum images, e.g., from the ASKAP surveys \citep{Hopkins2025-EMU, Koribalski2020}, the huge data volumes expected from SKA make advanced source finding tools, capable of finding extended, low surface brightness radio emission, a necessity. \\

\section*{Acknowledgments}

I like to thank my wonderful colleagues Ray Norris, Klaus Dolag, Anna Ivleva, and Ildar Khabibullin for many inspiring discussions. And I am grateful to both expert reviewers and the editors for their patience and constructive feedback on an earlier version of this chapter, leading to significant improvements. --- The Australian SKA Pathfinder is part of the Australia Telescope National Facility (ATNF) which is managed by CSIRO. Operation of ASKAP is funded by the Australian Government with support from the National Collaborative Research Infrastructure Strategy. ASKAP uses the resources of the Pawsey Supercomputing Centre. Establishment of ASKAP, the Murchison Radio-astronomy Observatory (MRO) and the Pawsey Supercomputing Centre are initiatives of the Australian Government, with support from the Government of Western Australia and the Science and Industry Endowment Fund. This paper includes archived data obtained through the CSIRO ASKAP Science Data Archive (CASDA). We acknowledge the Wajarri Yamatji as the traditional owners of the Observatory site.

\bibliographystyle{abbrvnat-maxbibnames4}
\bibliography{ORC-chapter} 

\end{document}